\documentclass[a4paper,11pt]{article}
\pdfoutput=1

\usepackage[utf8]{inputenc}
\usepackage{jheppub}
\usepackage{amsmath,amssymb,mathtools}
\usepackage{graphicx}
\usepackage{xspace}
\usepackage{subcaption}
\usepackage{xcolor}

\renewcommand{\tabcolsep}{2em}

\allowdisplaybreaks

\DeclareRobustCommand{\ensuremathrm}[1]{\ensuremath{\mathrm{#1}}\xspace}

\DeclareRobustCommand{\rd}{\ensuremathrm{d}} 

\DeclareRobustCommand{\Pg}{{\ensuremathrm{g}}\xspace}
\DeclareRobustCommand{\Pgg}{{\ensuremathrm{\gamma}}\xspace}

\DeclareRobustCommand{\GeV}{\ensuremathrm{GeV}\xspace}
\DeclareRobustCommand{\TeV}{\ensuremathrm{TeV}\xspace}

\DeclareRobustCommand{\pb}{\ensuremathrm{pb}\xspace}

\DeclareRobustCommand{\nnlojet}{NNLO\scalebox{0.8}{JET}\xspace}
\preprint{{\raggedleft ZU-TH 56/26\\ KA-TP-39-2026\\ }}

\title{Photon Pair Production at Hadron Colliders at NNLO QCD with Realistic Photon Isolation}

\author{T.\,Gehrmann$^{a}$, M.\,H\"ofer$^{b}$,  A.\,Huss$^{c}$, G.\,Stagnitto$^{d}$}

\affiliation{
        $^a$Physik-Institut, Universit\"at Z\"urich, Winterthurerstrasse 190, 8057 Z\"urich, Switzerland\\
        $^b$Institute for Theoretical Physics, Karlsruhe Institute of Technology, 76131 Karlsruhe, Germany\\
        $^c$Institut für Theoretische Physik und Astrophysik, Universit\"at W\"urzburg, Emil-Hilb-Weg 22, 97074 W\"urzburg, Germany\\
        $^d$Universit\`{a} di Genova \& INFN, Via Dodecaneso 33, 16146 Genova, Italy
        }

\abstract{The application of a fixed-size isolation cone to define isolated
  photons at hadron colliders admits contributions from collinear photon
  radiation off QCD partons and from parton-to-photon fragmentation processes.
  We compute the NNLO QCD corrections to the production of a pair of isolated
  photons, including these two contributions.  Our results allow us to derive
  theory predictions for photon pair observables that replicate the photon
  isolation prescription used in experimental analyses, which we demonstrate in
  a detailed phenomenological comparison to ATLAS di-photon data.  }

\keywords{Hadron Colliders, QCD Phenomenology, Photons, NNLO Corrections}

\begin{document}
\maketitle

\section{Introduction}\label{sec:intro}

Photon pair production at hadron colliders provides a clean final-state
signature with high invariant mass resolution. Despite its low branching
fraction, the Higgs boson decay mode to photon pairs has been decisive in the
initial Higgs boson discovery~\cite{ATLAS:2012yve,CMS:2012qbp} as well as in
follow-up precision studies of the Higgs boson
properties~\cite{ATLAS:2022fnp,CMS:2022wpo}. Likewise, di-photon signatures
feature in many searches for physics beyond the Standard Model.

Photon pair production at hadron colliders is mediated at Born level through
quark--antiquark annihilation. Following earlier studies in proton--antiproton
collisions~\cite{UA1:1988zam,UA2:1992yma,CDF:2012ool,D0:2013gxo} and in
pion--proton collisions~\cite{NA3:1985sth,WA70:1988btc}, the LHC is now
providing multi-differential precision measurements of di-photon
observables~\cite{ATLAS:2021mbt,CMS:2014mvm}.  The large size of next-to-leading
order (NLO) QCD corrections~\cite{Binoth:1999qq} to photon pair production has
motivated extensive work on higher-order perturbative corrections for this
process. These are known to next-to-next-to-leading order (NNLO) in
QCD~\cite{Catani:2011qz,Campbell:2016yrh,Gehrmann:2020oec}, and even the
third-order (N3LO) corrections were computed most
recently~\cite{Czakon:2026zhi}.

Isolated photons at hadron colliders are defined through an isolation cone of
fixed size around the photon direction in which only a limited amount of
hadronic energy is admitted.  The NLO calculation~\cite{Binoth:1999qq} of
di-photon production exactly reproduces this fixed-cone prescription. In all previous
NNLO~\cite{Catani:2011qz,Campbell:2016yrh,Gehrmann:2020oec} and
N3LO~\cite{Czakon:2026zhi} calculations, the fixed-cone isolation procedure is
replaced by smooth-cone (also called dynamical-cone)
isolation~\cite{Frixione:1998jh}, which lowers the hadronic energy cut towards
the centre of the cone where all emissions are vetoed, or by hybrid
isolation~\cite{Siegert:2016bre}, which combines a small smooth cone with a
fixed cone. The isolation parameters of the smooth cone are then tuned to mimic
the effect of the fixed-cone isolation that is applied in the experimental
measurement.

Theory predictions with smooth-cone isolation are considerably simpler to derive
than those with fixed-cone isolation. The underlying reason for this difference
lies in the production mechanisms of photons in a hadronic environment. Besides
the direct production of photons off an incoming or outgoing quark, which can be
computed at parton level, photons can also be produced in the course of the
parton-to-hadron transition.  This latter fragmentation process is described by
photon fragmentation functions~\cite{Koller:1978kq,Laermann:1982jr}, which
fulfil inhomogeneous DGLAP-type evolution equations~\cite{Altarelli:1977zs} with
non-perturbative boundary conditions that are only poorly known.  Various
parametrisations of photon fragmentation
functions~\cite{Owens:1986mp,Gluck:1992zx,Bourhis:1997yu} model these boundary
conditions based on light-meson fragmentation functions, and a recent attempt
has been made to estimate the photon fragmentation functions from final-state
photon yields in generic event generator
simulations~\cite{PuckNeuwirth:2026fwb}. Up to now, only data on non-isolated
photon production at LEP~\cite{Buskulic:1995au,Ackerstaff:1997nha} have been
used to directly constrain the photon fragmentation
functions~\cite{GehrmannDeRidder:1997gf,GehrmannDeRidder:1998ba}. Data from RHIC
on non-isolated~\cite{PHENIX:2012jgx} or loosely isolated~\cite{sPHENIX:2026zet}
photons may provide improved information on the photon fragmentation functions
in the future.

The fixed-cone isolation suppresses the fragmentation contribution, but
does not fully eliminate it. The direct and fragmentation processes also have a
close interplay at higher perturbative orders, where final-state collinear
parton--photon singularities from the direct process are absorbed into the mass
factorisation of the photon fragmentation function.  These singularities are
eliminated by the smooth-cone isolation, which does not admit any exactly
collinear radiation, thereby allowing for a stand-alone theory definition of the
direct photon production process. Experimental measurements have so far been
unable to implement this smooth-cone isolation, which is in principle
incompatible with the finite angular detector resolution. Consequently, all
experimental measurements of final-state photon observables rely on fixed-cone
isolation.

Incorporating fixed-cone isolation into theoretical predictions requires the
extraction of photon--parton collinear singularities from all direct
subprocesses and the computation of all photon fragmentation subprocesses to a
given order. For photon pair production, this has previously been achieved at
NLO~\cite{Binoth:1999qq}.  The antenna subtraction
method~\cite{GehrmannDeRidder:2005cm,Daleo:2006xa,Currie:2013vh} for NNLO
calculations of jet observables has been extended to incorporate collinear
singularities associated with final-state photon~\cite{Gehrmann:2022cih} and
hadron~\cite{Bonino:2024adk} production. This method has already been applied to
the production of single-photon observables at hadron colliders at
NNLO~\cite{Chen:2022gpk}, which were implemented in the \nnlojet parton-level
event generator~\cite{NNLOJET:2025rno} allowing for predictions with fixed-cone
isolation.

In this paper, we compute the NNLO QCD corrections to di-photon production at
hadron colliders, accounting for parton--photon collinear configurations and for
photon fragmentation processes. The details of the implementation are described
in Section~\ref{sec:calc}. We perform a phenomenological assessment of the
resulting predictions in Section~\ref{sec:exp}, using the ATLAS 13~TeV di-photon
measurements~\cite{ATLAS:2021mbt} as a benchmark. We conclude with an outlook in
Section~\ref{sec:conc}.

\section{Computation of isolated photon cross sections}
\label{sec:calc}

\subsection{Photon isolation}
\label{subsec:def_photons}

Photons in hadronic collisions originate from three main production
mechanisms. Direct photons are produced through the point-like QED coupling to
quarks in the hard scattering process and are typically well separated from
hadronic radiation. Fragmentation photons, on the other hand, arise during the
hadronisation of an ordinary jet production process. Their production is
described by non-perturbative parton-to-photon fragmentation functions $D_{p \to
  \gamma}$. Both direct and fragmentation photons are classified as primary
photons. The third category consists of secondary photons originating from
hadronic decays, such as $\pi^0 \to \gamma \gamma$. These account for the
majority of photons produced in hadronic collisions.

To suppress the large background from secondary photons and enhance the direct
photon contribution, experimental measurements impose photon isolation
criteria. These restrict the hadronic energy surrounding the photon to a maximum
value $E_T^{\rm max}$. Setting this limit to zero is neither experimentally
feasible nor infrared safe, as soft gluon emissions must remain unrestricted
throughout phase space to ensure the cancellation of infrared singularities. The
main isolation prescriptions used in experimental analyses and theoretical
calculations are summarised below:

\begin{itemize}
\item[1.]{\bf Fixed-Cone Isolation}: The hadronic transverse energy is computed
  within a cone of radius $R = \sqrt{(\Delta \eta)^2 + (\Delta \phi)^2}$ around
  the photon direction, with $\eta$ and $\phi$ denoting the pseudorapidity and
  azimuthal angle, respectively. The photon is considered isolated if the total
  hadronic energy $E_T^{\rm hadr}$ remains below a specified threshold $E_T^{\rm
    max}$, commonly parametrised as
\begin{equation}
E_T^{\rm max} = \varepsilon \, p_T^{\gamma} + E_T^{\rm thres} \, .
\end{equation}
This prescription is defined by three parameters $(R,\,\varepsilon, \,E_T^{\rm
  thres})$ and is used in all experimental measurements of photon production
cross sections to date.

\item[2.]{\bf Smooth-Cone Isolation~\cite{Frixione:1998jh}}: Instead of a single
  cone, all cones with radii $r_d$ up to a maximum radius $R_d$ are
  considered. A photon satisfies the isolation criterion if
\begin{equation}
E_T^{\rm hadr}(r_d) < E_T^{\rm max}(r_d) \quad \mbox{for all } \, r_d \leq R_d \, .
\end{equation}
The allowed hadronic energy decreases smoothly with the cone radius and vanishes
at $r_d=0$ using the profile
\begin{equation}
E_T^{\rm max}(r_d) = \varepsilon_d \, p_T^{\gamma} \left( \frac{1 - \cos r_d}{1 - \cos R_d } \right)^n \, ,
\end{equation}
with free parameters $\varepsilon_d > 0$ and $n>0$. By vetoing collinear
radiation in the photon direction, this prescription eliminates the
fragmentation contribution entirely. It is characterised by $(R_d, \,
\varepsilon_d, \, n)$. However, the finite granularity of electromagnetic
calorimeters prevents its exact experimental implementation, and it has
therefore not yet been used in measurements.

\item[3.]{\bf Hybrid Isolation~\cite{Siegert:2016bre}}: This prescription
  combines smooth-cone and fixed-cone isolation. A smooth-cone criterion with
  radius $R_d$ is applied first, eliminating radiation collinear to the photon
  and hence the fragmentation contribution. Events passing this requirement are
  subsequently subjected to fixed-cone isolation with radius $R$, where $R >
  R_d$. Hadronic radiation outside the inner cone is treated as in the standard
  fixed-cone prescription. Consequently, hybrid isolation is expected to provide
  a closer approximation to fixed-cone isolation than the smooth-cone
  prescription alone.
\end{itemize}

If fragmentation contributions are not included in the theoretical predictions, only smooth-cone or hybrid isolation can be applied, thereby requiring a tuning of the isolation
parameters to mimic the effect of the fixed-cone isolation used in all experimental measurements to date. For photon pair production,
NLO QCD predictions that fully account for photon fragmentation are implemented in the
DIPHOX parton-level event generator code~\cite{Binoth:1999qq}. In contrast, none of the available
NNLO~\cite{Catani:2011qz,Campbell:2016yrh,Gehrmann:2020oec} and N3LO~\cite{Czakon:2026zhi} calculations contains the photon fragmentation processes.

\subsection{\nnlojet implementation}
\label{subsec:calcNNLOJET}

Three partonic contributions enter the NNLO QCD corrections to di-photon
production: the double-virtual (VV) contribution, which consists of the two-loop
corrections to the Born process $q\bar q \to \gamma\gamma$; the real--virtual
(RV) contribution, involving one-loop amplitudes with an additional parton; and
the double-real (RR) contribution, with two additional partons. The
corresponding matrix elements are available in compact analytic
form~\cite{Anastasiou:2002zn,Bern:2003ck,Signer:1995np,Signer:1995a,DelDuca:1999pa}. At
the same perturbative order, the loop-induced $\Pg\Pg\to\Pgg\Pgg$ subprocess
contributes through the square of its one-loop amplitude~\cite{Bern:2001df},
which is included in our calculation.

Each contribution contains infrared singularities from unresolved soft or
collinear partons (RR and RV), or from loop integrations (RV and VV). These
singularities cancel upon combining all contributions and performing mass
factorisation for the parton distributions and fragmentation functions. We
achieve this cancellation using the antenna subtraction
method~\cite{GehrmannDeRidder:2005cm,Daleo:2006xa,Currie:2013vh}, as implemented
in the \nnlojet parton-level event generator.

Previous NNLO di-photon
calculations~\cite{Catani:2011qz,Campbell:2016yrh,Gehrmann:2020oec} employed
smooth-cone or hybrid isolation. We present here the first NNLO calculation with
fixed-cone isolation, which permits photon--parton collinear
configurations. These introduce additional singularities requiring subtraction
while preserving the photon's energy fraction within a collinear cluster of
partons. We handle these using fragmentation antenna
functions~\cite{Gehrmann:2022cih,Bonino:2024adk}, whose integrated forms depend
on the final-state momentum fraction. The associated fragmentation function mass
factorisation terms cancel their explicit poles. A detailed description of this
subtraction framework is given in~\cite{Gehrmann:2022cih,Bonino:2024adk}.

Since the additional photon--parton collinear subtraction terms are largely
independent of the QCD subtraction terms, the two can be combined additively. We
therefore build on the QCD subtraction framework previously implemented in
\nnlojet for di-photon production with hybrid isolation~\cite{Gehrmann:2020oec}.

\subsection{Fragmentation scale choice and power counting}
\label{subsec:muA}

Both the fragmentation contribution and the corresponding mass factorisation
terms depend on the fragmentation scale $\mu_A$, which should reflect the
characteristic energy of the process. Its choice requires particular care in the
presence of photon isolation.

Mass factorisation absorbs unresolved parton radiation into the bare parton
distributions and fragmentation functions. This radiation is inclusive in
transverse momentum relative to the parent parton, up to the factorisation
scale, which therefore determines the maximum radiation scale admitted by the
observable. For initial-state factorisation, choosing a scale of the order of
the di-photon invariant mass $m_{\gamma\gamma}$ or the photons' transverse
momenta $p_T^{\gamma}$ is appropriate, since isolated-photon cross sections
remain inclusive in initial-state radiation up to this scale.

For final-state photon fragmentation, however, the relevant scale is set by the
relative transverse momentum of the photon with respect to the fragmenting
parton--photon system~\cite{Dokshitzer:1987nm}. Without isolation, this scale
can be of the order of $p_T^{\gamma}$. Photon isolation substantially changes
this picture by restricting additional fragmentation radiation to the isolation
cone and limiting its hadronic energy~\cite{Chen:2022gpk}. Consequently, the
scale up to which the observable remains inclusive is reduced considerably.

We therefore choose the fragmentation scale close to the maximum invariant mass
allowed inside the isolation cone. For fixed-cone isolation with radius $R$ and
maximum hadronic energy $E_T^{\rm max}$, this scale is given by
\begin{equation}
m_{\rm cone} = \sqrt{E_T^{\rm max} \, p_T^{\gamma} \, R^2} + \mathcal{O}(R^3) \, ,
\label{eq:m_cone}
\end{equation}
assuming that the hadronic energy originates from a single parton emitted at a
distance $R$ from the photon. This approximation is applicable provided the
resulting scale remains above the hadronisation scale. Given the relatively
small values of $E_T^{\rm max}$ used experimentally, the resulting fragmentation
scales are typically of $\mathcal{O}(1\,\GeV)$ to $\mathcal{O}(10\,\GeV)$, well
below the renormalisation and initial-state factorisation scales, which are of
the order of $p_T^{\gamma}$ or $m_{\gamma\gamma}$.

Choosing $\mu_A$ of the order of $p_T^{\gamma}$ instead would transfer partonic
radiation up to this scale from the direct to the fragmentation contribution,
where it is subsequently included through resummation. However, radiation with
photon--parton invariant masses between $m_{\rm cone}$ and $p_T^{\gamma}$ is
either vetoed by isolation or corresponds to resolved out-of-cone configurations
that should remain in the direct contribution. Assigning such radiation to the
fragmentation contribution misrepresents its kinematics and underestimates its
impact, since collinear resummation in the fragmentation functions suppresses
contributions in the relevant momentum-fraction range for isolated photons.

More generally, cone isolation introduces a non-trivial hierarchy of
scales~\cite{Catani:2013oma} and generates non-global
logarithms~\cite{Balsiger:2018ezi,Ebert:2019zkb}, which may require dedicated
resummation~\cite{Becher:2022rhu}.

The hierarchy $\mu_A\ll \mu_R$ also affects the nominal coupling constant power
counting of the parton-to-photon fragmentation functions.  The usual assignment
of $\mathcal{O}(\alpha/\alpha_s)$ to the photon fragmentation functions is
justified only for $\mu_A = \mu_R$.  We instead assign them a perturbative order
of $\mathcal{O}(\alpha)$, since the logarithms in the fragmentation functions
are no longer large and cannot be identified with inverse powers of
$\alpha_s(\mu_R)$. We will see in the numerical results below that this power
counting is also supported by the relative numerical importance of the photon
fragmentation contributions.

With this power counting, the di-photon cross sections at the different perturbative orders read
\begin{eqnarray}
\rd \hat{\sigma}^{\gamma\gamma,{\rm LO}} &= &\rd \hat{\sigma}_{\rm dir}^{\rm LO} \, ,\nonumber \\
\rd \hat{\sigma}^{\gamma\gamma,{\rm NLO}} &= & \rd \hat{\sigma}_{\rm dir}^{\rm NLO} +  \rd \hat{\sigma}^{\rm NLO}_{\rm frag}  \, , \nonumber \\
\rd \hat{\sigma}^{\gamma\gamma,{\rm NNLO}} &= & \rd \hat{\sigma}_{\rm dir}^{\rm NNLO} + \rd \hat{\sigma}_{\rm frag}^{\rm NNLO} \, ,
\label{eq:sigma}
\end{eqnarray}
with the direct contributions
\begin{eqnarray}
\rd \hat{\sigma}_{\rm dir}^{\rm LO}  &= & \, \rd \hat{\sigma}_{\gamma\gamma}^{{\rm LO}},\nonumber \\
\rd \hat{\sigma}_{\rm dir}^{\rm NLO} &= &\rd \hat{\sigma}_{\gamma\gamma}^{{\rm NLO}} + \rd \hat{\sigma}_{\rm MF}^{{\rm NLO}}  \, , \nonumber  \\
\rd \hat{\sigma}_{\rm dir}^{\rm NNLO} &= & \rd \hat{\sigma}_{\gamma\gamma}^{{\rm NNLO}} + \rd \hat{\sigma}_{\rm MF}^{\rm NNLO} \, ,
\label{eq:sigmadir}
\end{eqnarray}
and the fragmentation contributions at the respective orders
\begin{eqnarray}
\rd \hat{\sigma}_{\rm frag}^{\rm NLO} &= &\sum_p \rd \hat{\sigma}^{{\rm LO}}_{\gamma p} \otimes D_{p \to \gamma}  \, , \nonumber  \\
\rd \hat{\sigma}_{\rm frag}^{\rm NNLO} &= & \sum_p \rd \hat{\sigma}_{\gamma p}^{{\rm NLO}} \otimes D_{p \to \gamma}  +
\sum_{p_1,p_2} \rd \hat{\sigma}^{{\rm LO}}_{p_1p_2} \otimes D_{p_1 \to \gamma} \otimes D_{p_2 \to \gamma}
\, .
\label{eq:sigmafrag}
\end{eqnarray}
The sums over the parton indices $(p,p_1,p_2)$ run over all final-state partons,
and $D_{p\to\gamma}$ are the mass-factorised photon fragmentation functions. The
cross section $\rd \hat{\sigma}_{ij}$ denotes the production of hard resolved
particles $i,j$ and $\rd \hat{\sigma}_{\rm MF}$ contains all parton--photon mass
factorisation counter-terms of the fragmentation functions.

The above decomposition allows us to distinguish direct, single fragmentation
and double fragmentation contributions, according to the number of $D_{p \to
  \gamma}$ appearing.

\subsection{Comparison with DIPHOX}
\label{subsec:comp}

NLO QCD corrections to di-photon production with fixed-cone isolation, including
the single and double fragmentation processes, have been calculated and
implemented in the DIPHOX code~\cite{Binoth:1999qq}. These predictions allow for
a validation of the direct contribution up to NLO and of the fragmentation
contributions up to NNLO (employing our counting of orders) in \nnlojet,
comprising the single fragmentation contribution at NLO and NNLO and the double
fragmentation contribution, which enters at NNLO.

In order to compare with DIPHOX, we consider proton--proton collisions at
$\sqrt{s}=14\,\TeV$. The following cuts on the transverse momenta and rapidities
of the two photons, and on their angular separation, are imposed:
\begin{equation}
p_{\mathrm{T},\gamma_1},\, p_{\mathrm{T},\gamma_2} > 25 \, \GeV, \quad | y_{\gamma_1} |,\, | y_{\gamma_2} | < 2.5, \quad \Delta R_{\gamma\gamma} > 0.3 \, .
\end{equation}
A fixed-cone photon isolation with the parameters
\begin{equation}
R = 0.4, \quad \varepsilon=0, \quad E_T^{\rm thres} = 15\, \GeV
\end{equation}
is applied. We set all scales to half the di-photon invariant mass, i.e.\ $\mu_R
= \mu_F = \mu_A = m_{\gamma\gamma}/2$, and use the CT10 PDF
set~\cite{Lai:2010vv}, the BFG2 fragmentation functions~\cite{Bourhis:1997yu}
and $\alpha = 1/137$.

\begin{table}
\centering
\renewcommand{\tabcolsep}{1em}
\begin{tabular}{|l|r|r|}
\hline
                                                 & \multicolumn{1}{c|}{\nnlojet}   & \multicolumn{1}{c|}{DIPHOX}     \\ \hline
$\sigma_{{\rm dir}}^{{\rm LO}}$                  & $(20.2094 \pm 0.0014) \, \pb$ & $(20.2061 \pm 0.0017) \, \pb$ \\ \hline
$\sigma_{{\rm dir}}^{{\rm NLO, only}}$           & $(5.041 \pm 0.022) \, \pb$    & $(4.985 \pm 0.021) \, \pb$    \\ \hline
$\sigma_{{\rm frag}}^{{\rm NLO}}$                & $(12.8140 \pm 0.0042) \, \pb$ & $(12.8191 \pm 0.0033) \, \pb$ \\ \hline
$\sigma_{{\rm frag}}^{{\rm NNLO, only}}$         & $(12.866 \pm 0.044) \, \pb$   & $(12.771 \pm 0.056) \, \pb$   \\
\quad single fragmentation                       & $(11.792 \pm 0.044) \, \pb$   & $(11.698 \pm 0.056) \, \pb$   \\
\quad double fragmentation                       & $(1.0743 \pm 0.0002) \, \pb$  & $(1.0734 \pm 0.0002) \, \pb$  \\ \hline
\end{tabular}
\caption{Comparison of direct and fragmentation contributions to the di-photon
  cross section obtained with \nnlojet and DIPHOX.  The superscript `only'
  indicates the increment of the cross section that is incurred at a given
  perturbative order.  The counting of perturbative orders is defined in
  (\ref{eq:sigma})--(\ref{eq:sigmafrag}).  Since DIPHOX assigns a power counting
  of $\mathcal{O}(\alpha/\alpha_s)$ to the photon fragmentation functions, its
  single (double) fragmentation contribution is offset by one (two) perturbative
  order(s) compared to \nnlojet.}
\label{tab:comp_NNLOJET_DP}
\end{table}

We performed the comparison against DIPHOX for each partonic subprocess,
following the subprocess decomposition of DIPHOX, and we compared fiducial cross
sections and distributions in the di-photon invariant mass $m_{\gamma\gamma}$,
in the rapidities $y_{\gamma_1}$ and $y_{\gamma_2}$ of the two photons and in
their angular separation $\Delta R_{\gamma\gamma}$. In all cases, the agreement
is at the 1\% or sub-per-cent level, thus validating our implementation. For
reference, in Table~\ref{tab:comp_NNLOJET_DP} we report the DIPHOX and \nnlojet
results for the different contributions to the di-photon cross
section.\footnote{In the course of this comparison we identified several
implementation issues in DIPHOX version 1.3.3\_4, which have been reported to
the DIPHOX authors. They mainly affect the single fragmentation contribution,
which they lower by about 7.5\% in the set-up considered here, corresponding to
about 3.6\% of the total fiducial cross section. The DIPHOX numbers in
Table~\ref{tab:comp_NNLOJET_DP} are obtained with these bugs corrected.}

\section{Results}
\label{sec:exp}

Our numerical predictions are made for the ATLAS 13~TeV di-photon fiducial
region~\cite{ATLAS:2021mbt}. The two photons with the highest transverse momenta
are required to satisfy
\begin{equation}
p_{\mathrm{T},\gamma_1} > 40~\GeV\,, \qquad p_{\mathrm{T},\gamma_2} > 30~\GeV\,, \qquad |\eta^{\gamma}| < 2.37 \;\;\text{excluding}\;\; 1.37 < |\eta^{\gamma}| < 1.52\,,
\end{equation}
and to be separated by $\Delta R_{\gamma\gamma} > 0.4$, so that their isolation
cones do not overlap. The ATLAS study~\cite{ATLAS:2021mbt} already compared its
data with NNLO QCD predictions based on hybrid isolation taken
from~\cite{Gehrmann:2020oec}.

Our numerical predictions use the PDF4LHC21 PDF
set~\cite{PDF4LHCWorkingGroup:2022cjn} with $\alpha_s(M_Z)=0.118$ and central
scales $\mu_R=\mu_F=m_{\gamma\gamma}/2$. The photons couple with
$\alpha=\alpha(0)=1/137.036$, in the direct as well as in the fragmentation
contributions.

The fixed-cone isolation predictions use $R=0.2$, $\varepsilon=0.09$ and $E_T^{\rm
  thres}=0$. Following the argumentation in Section~\ref{subsec:muA}, the
central value of the fragmentation scale $\mu_A$ is chosen to be of the order of
$m_{\rm cone}$.  Since this scale affects both photons in the di-photon system,
we refrain from using the individual $p_T^{\gamma}$ in the determination of
$\mu_A$ from the event kinematics.  Instead, we replace $p_T^{\gamma}$ in
(\ref{eq:m_cone}) by $p_T^{\gamma,{\rm aux}} =\max(p_T^{\gamma,{\rm
    min}},m_{\gamma\gamma}/2)$, yielding a fragmentation scale
\begin{equation}
\mu_A=R\sqrt{\varepsilon}\,p_T^{\gamma,{\rm aux}}=R\sqrt{\varepsilon}\,\max(p_T^{\gamma,{\rm min}},m_{\gamma\gamma}/2)\,.
\label{eq:muAcentral}
\end{equation}
For definiteness, we take $p_T^{\gamma,{\rm min}} = 50~\GeV$, which is slightly
larger than the fiducial thresholds applied to the leading and subleading
photons, thereby avoiding scale variations leading to values of $\mu_A$ below
$1.5~\GeV$, where the parametrisations of the photon fragmentation functions are
invalid.  For the parton-to-photon fragmentation functions, we use the BFG2
set~\cite{Bourhis:1997yu} as default and the GRV set~\cite{Gluck:1992zx} for
comparison.

In comparison to single-photon and photon-plus-jet
production~\cite{ATLAS:2017xqp,ATLAS:2019buk,Chen:2022gpk}, which use larger
cone sizes $R=0.4$ and apply larger thresholds on the photon transverse momenta,
di-photon production observables at $R=0.2$ (as measured
in~\cite{ATLAS:2021mbt}) are typically sensitive to lower values of $\mu_A$. For
future studies, it would be desirable to have common isolation parameters for
single-photon and di-photon observables, and first steps in this direction were
taken by ATLAS in~\cite{ATLAS:2023yrt} with single-photon measurements with
$R=0.2$.

Hybrid-isolation predictions are obtained with $R=0.2$, $\varepsilon=0.09$ for
the outer cone and $R_d=0.1$, $\varepsilon_d=0.09$, $n=1$ for the inner cone.
Theoretical uncertainties are estimated using 15-point scale variation for
fixed-cone predictions and 7-point scale variation for the hybrid predictions,
rescaling $\mu_R,\mu_F,\mu_A$ (fixed cone) or $\mu_R,\mu_F$ (hybrid)
individually by factors of 2 and 1/2 and discarding pairs of variations in
opposite directions.

The ATLAS di-photon measurement~\cite{ATLAS:2021mbt} presents two types of
observables. The distributions in the di-photon invariant mass
$m_{\gamma\gamma}$ and in the transverse momenta of the individual photons
$p_{\mathrm{T},\gamma_1}$ and $p_{\mathrm{T},\gamma_2}$, as well as the distribution
in the Collins--Soper scattering angle $|\cos\theta^*|$ are well-defined
observables for the Born-level process $q\bar q \to \gamma\gamma$. Our
calculation allows us to compute these distributions to NNLO QCD accuracy. In
the same study, ATLAS also measures distributions in the transverse momentum of
the di-photon pair $p_{\mathrm{T},\gamma\gamma}$ and in the three event shape
variables
\begin{eqnarray}
a_{\mathrm{T},\gamma\gamma} &=& 2\frac{|p_{x,\gamma_1}p_{y,\gamma_2}
- p_{y,\gamma_1}p_{x,\gamma_2} |}
{|\vec{p}_{\mathrm{T},\gamma_1} - \vec{p}_{\mathrm{T},\gamma_2}|}\,, \\
\phi^*_\eta &=& \tan\frac{\pi-\Delta \phi_{\gamma\gamma}}{2}
\sqrt{1-\tanh^2(\Delta\eta_{\gamma\gamma}/2)}\,, \\
\phi_{{\rm acop}}&=&\pi-\Delta\phi_{\gamma\gamma}\,.
\end{eqnarray}
These variables represent the transverse component of
$p_{\mathrm{T},\gamma\gamma}$ with respect to the thrust axis,
$a_{\mathrm{T},\gamma\gamma}$, the angular variable $\phi^*_\eta$ and the
acoplanarity, $\phi_{{\rm acop}}$.  All these variables require a partonic
transverse momentum recoil to assume non-vanishing values. Consequently, the
underlying Born process corresponds to a di-photon-plus-parton final state. The
NNLO QCD corrections to these di-photon event shape distributions were computed
in~\cite{Buccioni:2025bkl}, using a hybrid photon isolation prescription. In the
context of the calculation performed here, which is based on the di-photon
Born-level process, we can compute these distributions to NLO for fixed-cone
isolation.

\subsection{NNLO predictions for inclusive di-photon observables}

\begin{figure}[t]
  \centering
  \includegraphics[width=0.49\textwidth]{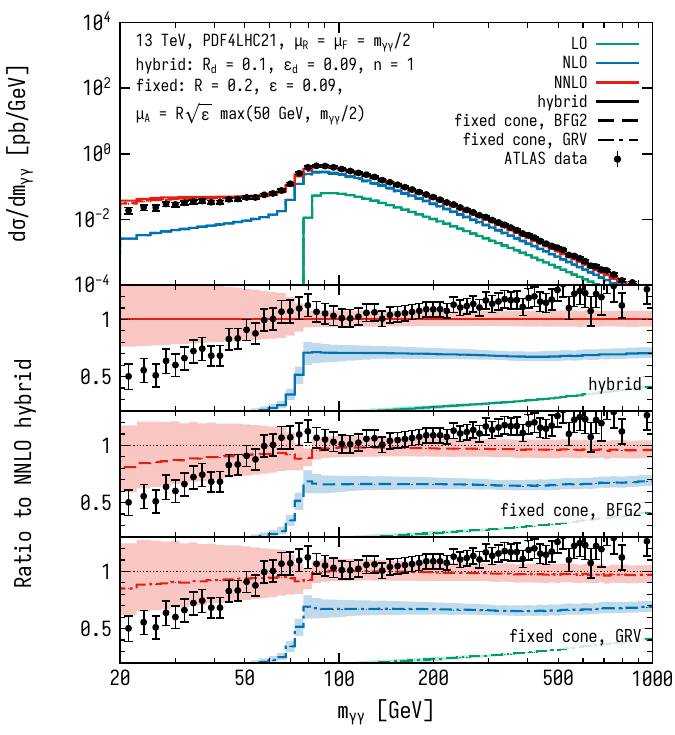}
  \hfill
  \includegraphics[width=0.49\textwidth]{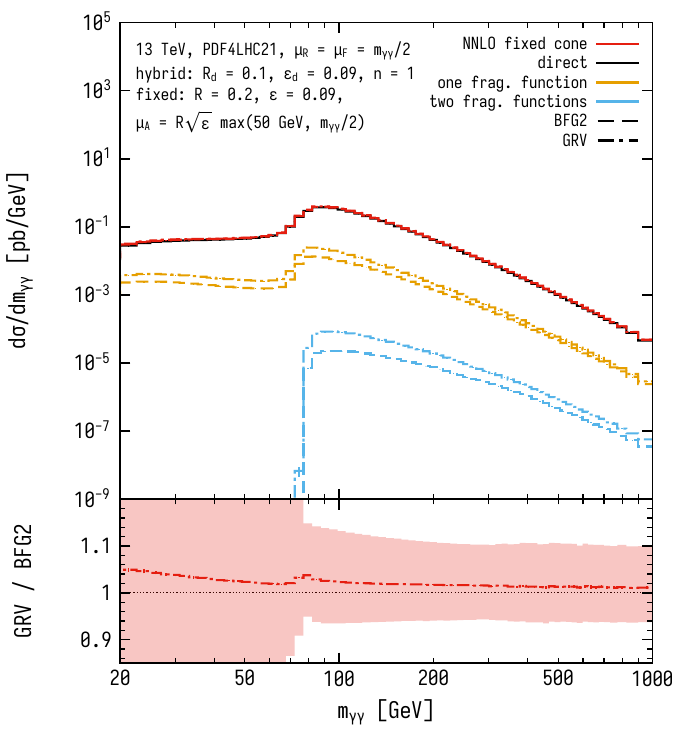}
  \caption{Differential cross section as a function of the invariant mass of
    the photon pair, $m_{\gamma\gamma}$, in the ATLAS 13~TeV di-photon fiducial
    region~\cite{ATLAS:2021mbt}. Left: LO, NLO and NNLO predictions with
    fixed-cone isolation (BFG2 and GRV fragmentation functions) and with hybrid
    isolation, compared to ATLAS data; lower panels: ratio to the NNLO hybrid
    prediction, for hybrid and for fixed-cone (BFG2, GRV) isolation. Right:
    decomposition of the NNLO fixed-cone predictions with BFG2 and GRV
    fragmentation functions into the direct contribution and the contributions
    with one and two photon fragmentation functions; lower panel: ratio of the
    GRV to the BFG2 full NNLO fixed-cone prediction.}
  \label{fig:yy_m}
\end{figure}

\begin{figure}[t]
  \centering
  \includegraphics[width=0.49\textwidth]{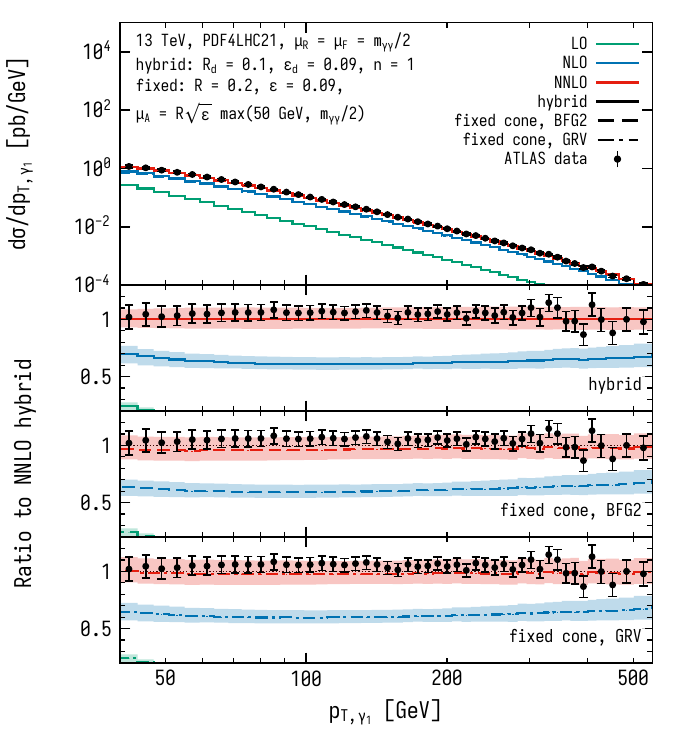}
  \hfill
  \includegraphics[width=0.49\textwidth]{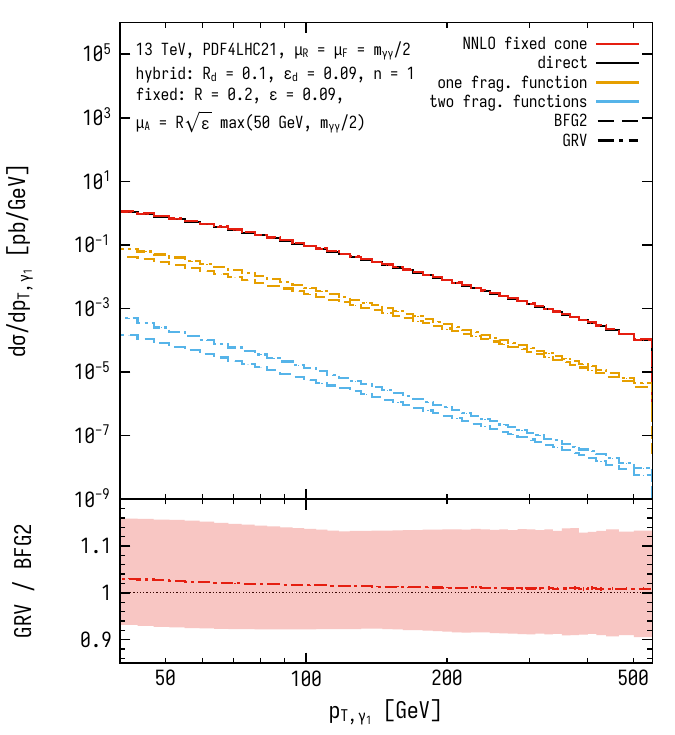}\\
  \includegraphics[width=0.49\textwidth]{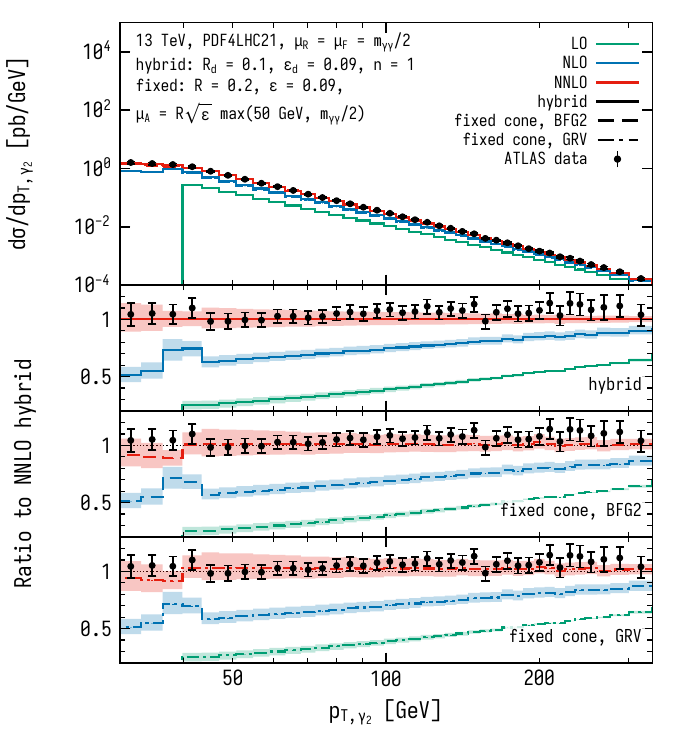}
  \hfill
  \includegraphics[width=0.49\textwidth]{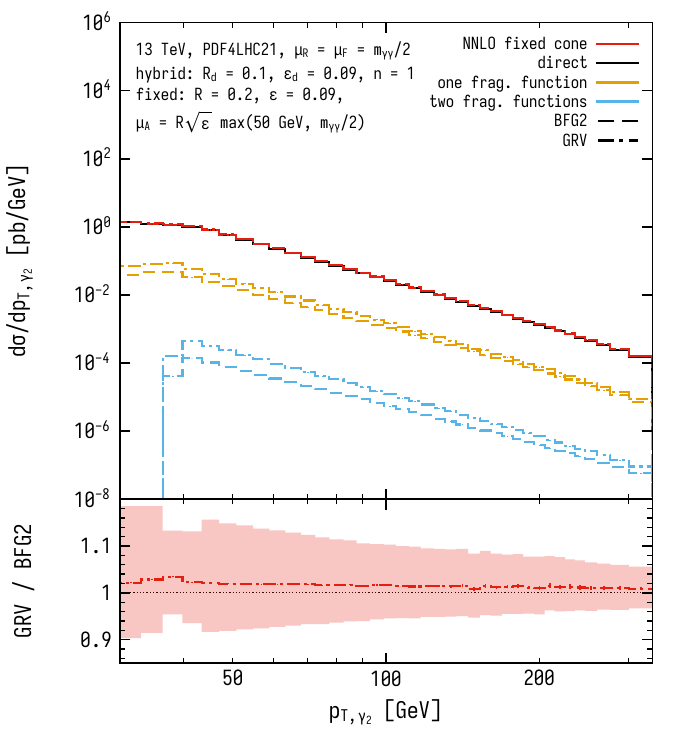}
  \caption{Differential cross section as a function of the transverse momentum
    of the leading (top) and subleading (bottom) photon,
    $p_{\mathrm{T},\gamma_{1}}$, $p_{\mathrm{T},\gamma_{2}}$, in the ATLAS
    13~TeV di-photon fiducial region~\cite{ATLAS:2021mbt}. Left: LO, NLO and
    NNLO predictions with fixed-cone isolation (BFG2 and GRV fragmentation
    functions) and with hybrid isolation, compared to ATLAS data; lower panels:
    ratio to the NNLO hybrid prediction, for hybrid and for fixed-cone (BFG2,
    GRV) isolation. Right: decomposition of the NNLO fixed-cone predictions with
    BFG2 and GRV fragmentation functions into the direct contribution and the
    contributions with one and two photon fragmentation functions; lower panel:
    ratio of the GRV to the BFG2 full NNLO fixed-cone prediction.}
  \label{fig:ph12_pt}
\end{figure}

\begin{figure}[t]
  \centering
  \includegraphics[width=0.49\textwidth]{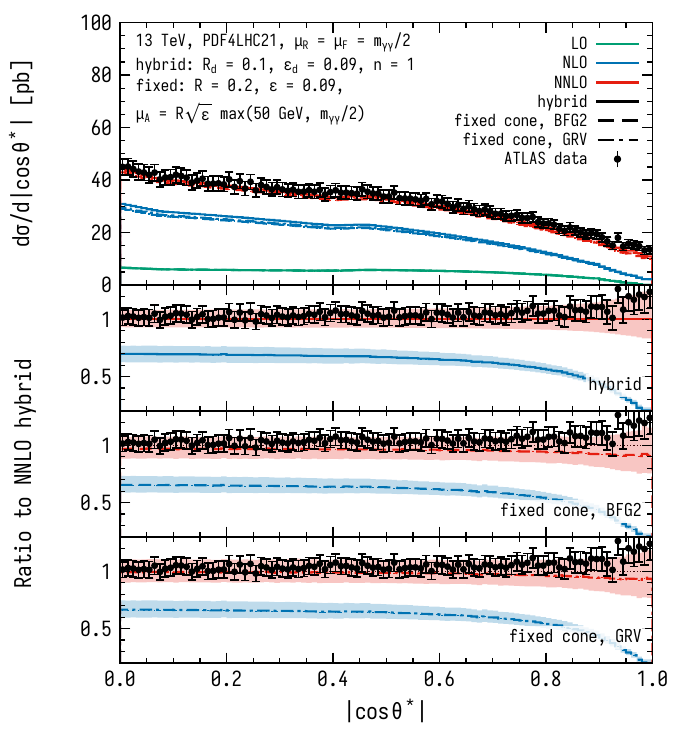}
  \hfill
  \includegraphics[width=0.49\textwidth]{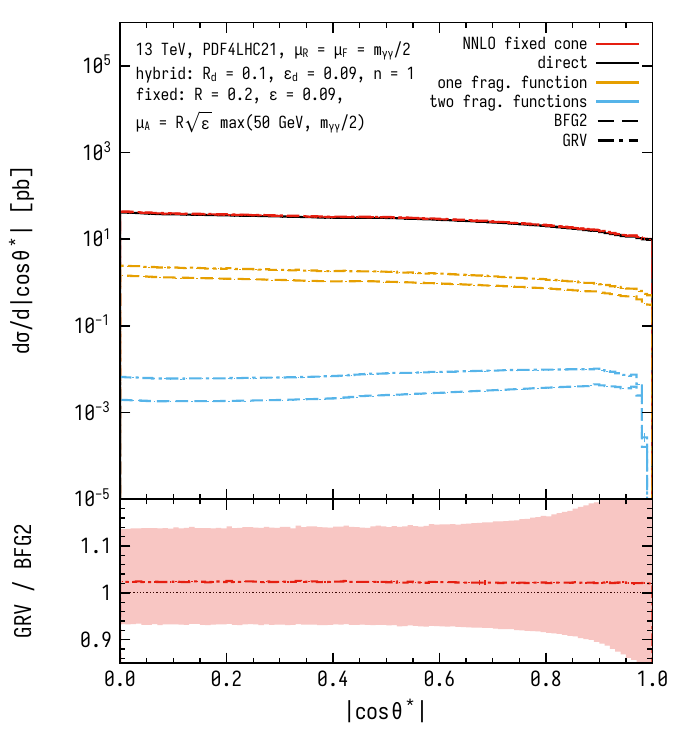}
  \caption{Differential cross section as a function of the cosine of the
    scattering angle in the Collins--Soper frame, $|\cos\theta^*|$, in the ATLAS
    13~TeV di-photon fiducial region~\cite{ATLAS:2021mbt}. Left: LO, NLO and
    NNLO predictions with fixed-cone isolation (BFG2 and GRV fragmentation
    functions) and with hybrid isolation, compared to ATLAS data; lower panels:
    ratio to the NNLO hybrid prediction, for hybrid and for fixed-cone (BFG2,
    GRV) isolation. Right: decomposition of the NNLO fixed-cone predictions with
    BFG2 and GRV fragmentation functions into the direct contribution and the
    contributions with one and two photon fragmentation functions; lower panel:
    ratio of the GRV to the BFG2 full NNLO fixed-cone prediction.}
  \label{fig:yy_cosTS}
\end{figure}

Figure~\ref{fig:yy_m} shows the invariant mass $m_{\gamma\gamma}$ distribution
of the di-photon pair. The left frame compares the predictions at different
perturbative orders to the ATLAS 13~TeV di-photon data~\cite{ATLAS:2021mbt},
while the right frame displays the magnitude of the contributions from direct
di-photon production, single fragmentation and double fragmentation, for both
BFG2 and GRV photon fragmentation functions.  Previous NNLO
calculations~\cite{Catani:2011qz,Campbell:2016yrh,Gehrmann:2020oec} that use
smooth-cone or hybrid isolation already established the large size of the NNLO
QCD corrections, with an NNLO-to-NLO $K$-factor of about 1.4 for the fiducial
cross section~\cite{Gehrmann:2020oec}. In the set-up considered here, the NNLO
corrections amount to +40\% to +50\% in the high-mass region
$m_{\gamma\gamma}\geq 80~\GeV$, while being even larger and kinematics-dependent
at lower invariant masses. The qualitative change in the distribution around
$m_{\gamma\gamma}\approx 80~\GeV$ arises from the transverse momentum cuts on
the individual photons.  At Born level, transverse momentum conservation
requires the two photons to have equal transverse momenta and to be back-to-back
in the transverse plane.  The leading-photon transverse momentum cut therefore
implies $m_{\gamma\gamma}\geq80\,\GeV$.  Below this boundary, a transverse
momentum imbalance is required, and the cross section becomes increasingly
sensitive to higher-order radiation.  At sufficiently small invariant masses,
the two photons are forced into the same transverse hemisphere.  This
Born-forbidden region is thus more sensitive to higher-order real radiation
contributions than the bulk region at high invariant masses.  The
hybrid-isolation predictions are included in Figure~\ref{fig:yy_m} as a
baseline. The fixed-cone isolation prediction at NNLO is slightly lower than the
hybrid-isolation baseline, for both the BFG2 and GRV photon fragmentation
functions. In the high-mass region, their difference amounts to a reduction by
about 3\% for BFG2 and 1--2\% for GRV. This discrepancy becomes more pronounced
towards lower invariant masses, reaching up to $-20\%$ for BFG2 and $-15\%$ for
GRV at $m_{\gamma\gamma}= 20~\GeV$. Since the hybrid-isolation baseline lies
above the data at these low invariant masses, the fixed-cone predictions provide
a considerably better description of the experimental data there.

The decomposition into direct, single fragmentation and double fragmentation
contributions depends on the chosen fragmentation scale. For the central value
of $\mu_A$ defined in (\ref{eq:muAcentral}), we observe in
Figure~\ref{fig:yy_m} (right) that the invariant mass distribution is largely
dominated by the direct contribution.  In the high-mass region, the relative
size of the contributions is nearly constant, with single fragmentation
contributing a few per cent and double fragmentation being below 0.1\%. The
single fragmentation contribution increases to 10--15\% of the total for lower
$m_{\gamma\gamma}$, while the double fragmentation piece vanishes in this
kinematical region due to the required recoil kinematics. The predictions with
GRV fragmentation functions are about 2\% larger than those with BFG2 in the
high-mass region, and up to 6\% larger for lower masses.

The transverse momentum distributions for the leading and subleading photons in
Figure~\ref{fig:ph12_pt} exhibit less pronounced kinematic structure than the
invariant mass distribution, except for the presence of a Sudakov shoulder in
the $p_{\mathrm{T},\gamma_{2}}$ distribution, which occurs at the kinematical
cut on $p_{\mathrm{T},\gamma_{1}}$. These distributions were well described at
NNLO already with hybrid
isolation~\cite{Catani:2011qz,Campbell:2016yrh,Gehrmann:2020oec}. For
$p_{\mathrm{T},\gamma_{1}}$, the fixed-cone isolation predictions are a few per
cent lower than the hybrid-isolation predictions. For
$p_{\mathrm{T},\gamma_{2}}$ above the Sudakov shoulder, they are instead
slightly higher, by 1--3\%, while below it they are lower by about 10\%.  Since
the data lie a few per cent above the NNLO predictions, fixed-cone isolation
leads to a marginally better description of the $p_{\mathrm{T},\gamma_{2}}$
distribution and a marginally worse one of the $p_{\mathrm{T},\gamma_{1}}$
distribution.  The observed hierarchy of the different contributions closely
resembles what was observed in the high-mass region of the $m_{\gamma\gamma}$
distribution, with a near-constant single fragmentation contribution of a few
per cent, and double fragmentation below 0.1\%.

The distribution in the Collins--Soper scattering angle $|\cos\theta^*|$,
shown in Figure~\ref{fig:yy_cosTS}, has a Born-level forbidden region near the forward
limit $|\cos\theta^*|\to 1$. Consequently, the already large NLO and NNLO
corrections increase even further towards this limit. The data are well
described at NNLO with hybrid isolation. Applying fixed-cone isolation lowers
the predictions by a few per cent in the central region, similar to what was
observed for the $p_{\mathrm{T},\gamma_1}$ distribution, and by up to about 8\%
towards the forward limit.

\subsection{NLO predictions for di-photon production with finite recoil momentum}

The distributions in the transverse momentum of the di-photon pair
$p_{\mathrm{T},\gamma\gamma}$ and in the event shape variables
$a_{\mathrm{T},\gamma\gamma}$, $\phi^*_\eta$ and $\phi_{{\rm acop}}$ correspond
to Born-level processes with a partonic recoil in the final state.  We stress
that in the context of the NNLO corrections to the di-photon Born-level process,
we can compute these observables to NLO.

\begin{figure}[t]
  \centering
  \includegraphics[width=0.49\textwidth]{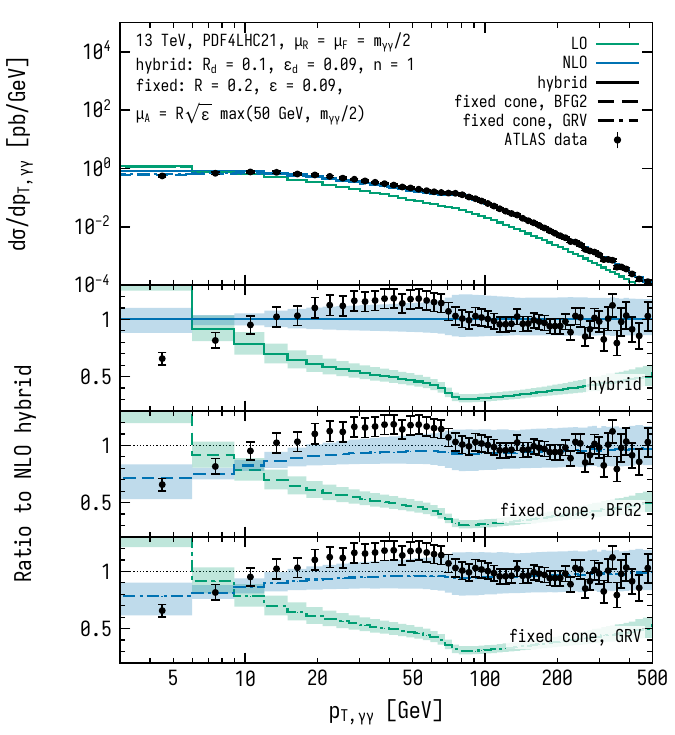}
  \hfill
  \includegraphics[width=0.49\textwidth]{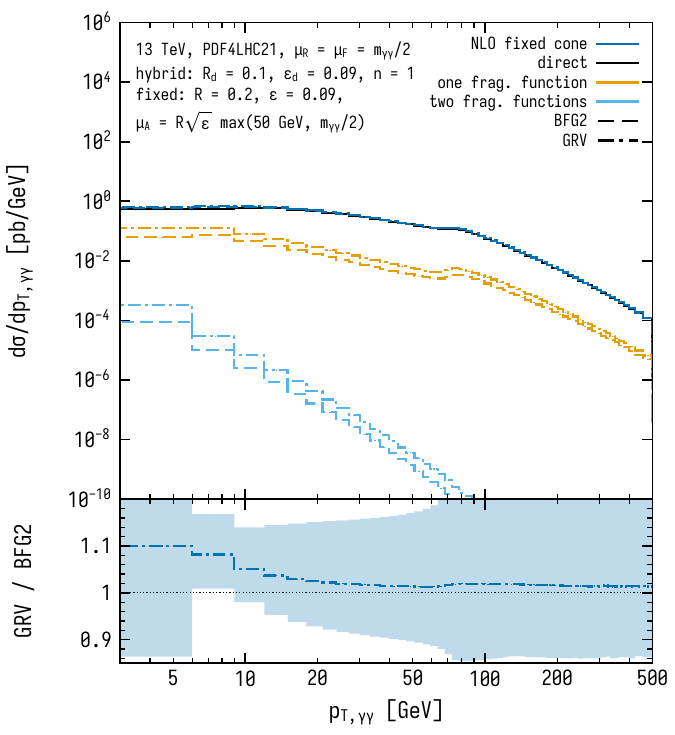}
  \caption{Differential cross section as a function of the transverse momentum
    of the photon pair, $p_{\mathrm{T},\gamma\gamma}$, in the ATLAS 13~TeV
    di-photon fiducial region~\cite{ATLAS:2021mbt}. Left: LO and NLO predictions
    with fixed-cone isolation (BFG2 and GRV fragmentation functions) and with
    hybrid isolation, compared to ATLAS data; lower panels: ratio to the NLO
    hybrid prediction, for hybrid and for fixed-cone (BFG2, GRV)
    isolation. Right: decomposition of the NLO fixed-cone predictions with BFG2
    and GRV fragmentation functions into direct, single fragmentation and double
    fragmentation contributions; lower panel: ratio of the GRV to the BFG2 full
    NLO fixed-cone prediction.}
  \label{fig:yy_pT}
\end{figure}

\begin{figure}[t]
  \centering
  \includegraphics[width=0.49\textwidth]{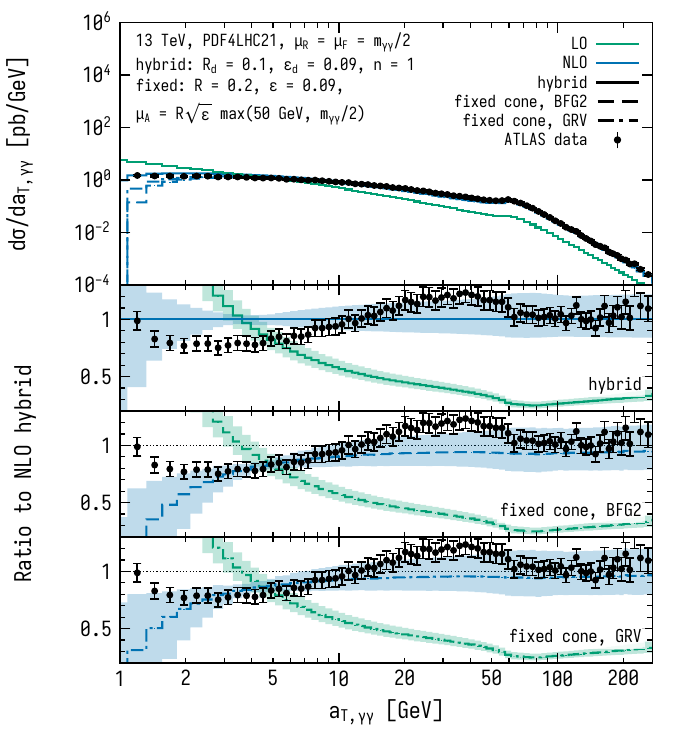}
  \hfill
  \includegraphics[width=0.49\textwidth]{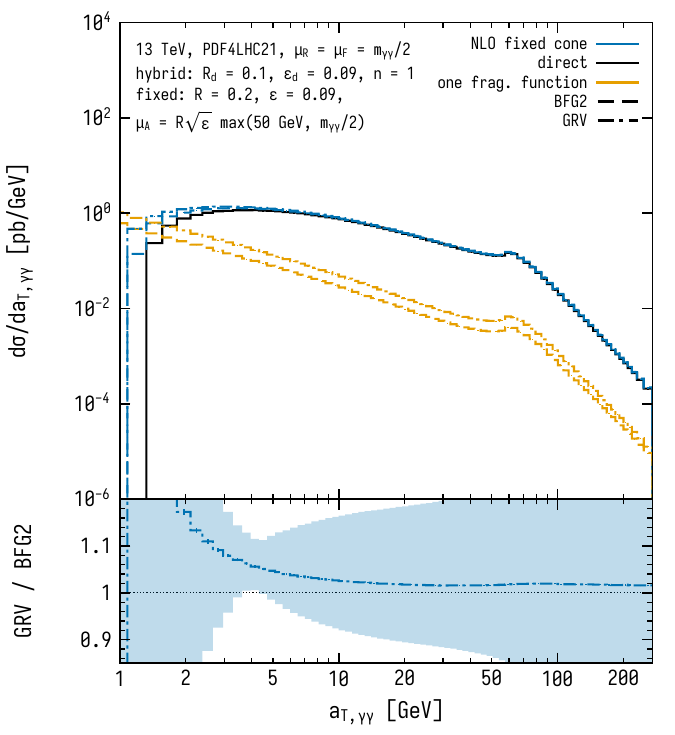}\\
    \includegraphics[width=0.49\textwidth]{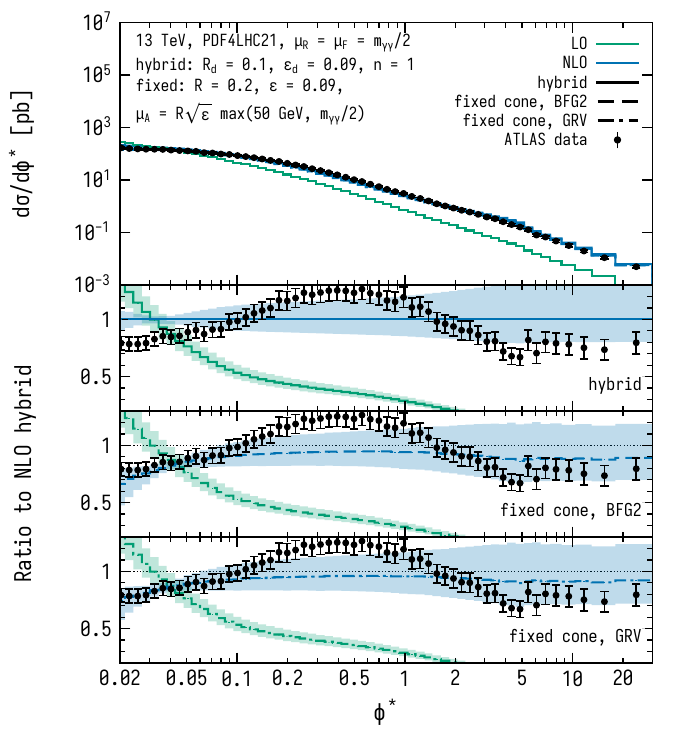}
  \hfill
  \includegraphics[width=0.49\textwidth]{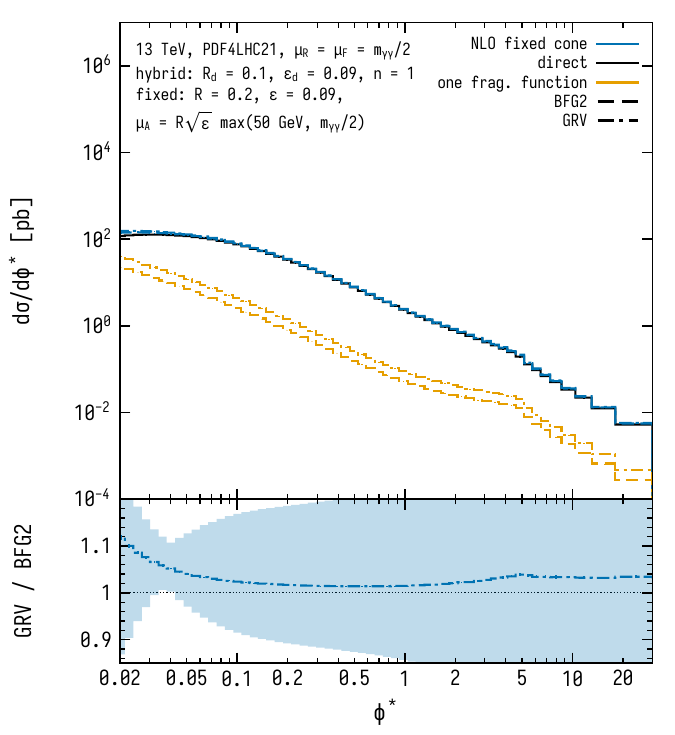}
  \caption{Differential cross section as a function of the transverse thrust
    $a_{\mathrm{T},\gamma\gamma}$ (top) and of the angular variable
    $\phi^*_\eta$ (bottom), in the ATLAS 13~TeV di-photon fiducial
    region~\cite{ATLAS:2021mbt}. Left: LO and NLO predictions with fixed-cone
    isolation (BFG2 and GRV fragmentation functions) and with hybrid isolation,
    compared to ATLAS data; lower panels: ratio to the NLO hybrid prediction,
    for hybrid and for fixed-cone (BFG2, GRV) isolation. Right: decomposition of
    the NLO fixed-cone predictions with BFG2 and GRV fragmentation functions
    into direct and single fragmentation contributions; lower panel: ratio of
    the GRV to the BFG2 full NLO fixed-cone prediction. At this order the
    contribution with two fragmentation functions vanishes for these
    observables, and it is not shown.}
  \label{fig:yy_shapes}
\end{figure}

\begin{figure}[t]
  \centering
  \includegraphics[width=0.49\textwidth]{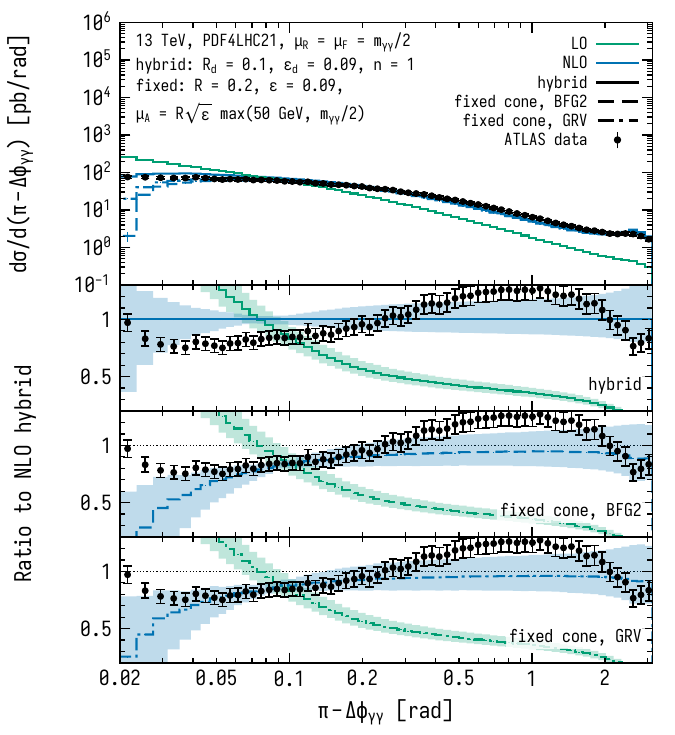}
  \hfill
  \includegraphics[width=0.49\textwidth]{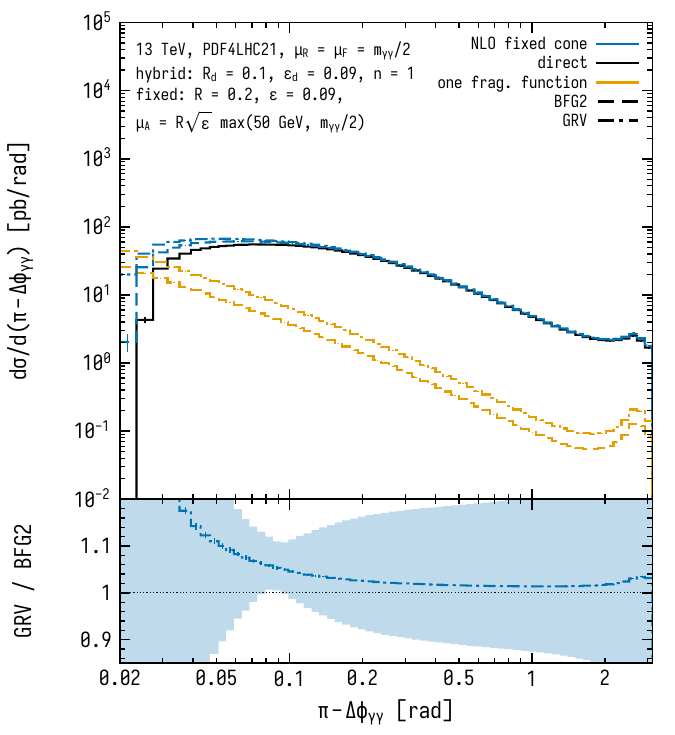}
  \caption{Differential cross section as a function of the acoplanarity,
    $\phi_{{\rm acop}}=\pi-\Delta\phi_{\gamma\gamma}$, in the ATLAS 13~TeV
    di-photon fiducial region~\cite{ATLAS:2021mbt}. Left: LO and NLO predictions
    with fixed-cone isolation (BFG2 and GRV fragmentation functions) and with
    hybrid isolation, compared to ATLAS data; lower panels: ratio to the NLO
    hybrid prediction, for hybrid and for fixed-cone (BFG2, GRV)
    isolation. Right: decomposition of the NLO fixed-cone predictions with BFG2
    and GRV fragmentation functions into direct and single fragmentation
    contributions; lower panel: ratio of the GRV to the BFG2 full NLO fixed-cone
    prediction. At this order the contribution with two fragmentation functions
    vanishes for this observable, and it is not shown.}
  \label{fig:yy_piMDphi}
\end{figure}

Figure~\ref{fig:yy_pT} displays the transverse momentum distribution of the
di-photon pair and compares it to the ATLAS data~\cite{ATLAS:2021mbt}. A
non-trivial kinematical feature can be identified in this distribution around
$p_{\mathrm{T},\gamma\gamma}=70~\GeV$, which is induced by the transverse
momentum cuts on the individual photons. In the low transverse momentum region,
$p_{\mathrm{T},\gamma\gamma}<70~\GeV$, the two photons predominantly form a
nearly back-to-back configuration with a small transverse momentum imbalance
induced by a partonic recoil. At high transverse momenta
$p_{\mathrm{T},\gamma\gamma}>70~\GeV$, these configurations are complemented by
photon pairs in the same hemisphere, recoiling against a parton with their
combined transverse momentum. The NLO corrections to this distribution are
large, and the NLO prediction with hybrid isolation provides a very good
description of the data at high transverse momenta. In this kinematical region,
the fixed-cone predictions are smaller than the hybrid-isolation predictions, by
about 5\%, slightly less for the GRV than for the BFG2 parametrisation, thereby
providing a description of the data of similar quality. At lower transverse
momenta, hybrid isolation at NLO does not fully describe the kinematical shape
of the data, with a substantial overprediction towards the lowest values of
$p_{\mathrm{T},\gamma\gamma}$, which persists even if NNLO
corrections~\cite{Buccioni:2025bkl} are included (not shown here).  In this
region, the fixed-cone NLO predictions are considerably lower than those for
hybrid isolation, by up to 30\% for BFG2 and up to 20\% for GRV, thereby
providing a substantially improved description of the ATLAS data for
$p_{\mathrm{T},\gamma\gamma}<12~\GeV$. As for the NNLO di-photon distributions
in Figures~\ref{fig:yy_m}--\ref{fig:yy_cosTS}, the fixed-cone isolation
predictions are dominated by the direct contribution, which is, however, less
overwhelming here. Single fragmentation contributions account for a few per cent
at high transverse momenta and for 10--20\% at low transverse momenta. Double
fragmentation contributions remain negligible, below 0.1\%. As before, the
fixed-cone predictions based on the GRV fragmentation functions are larger than
those based on BFG2, by 10\% at low $p_{\mathrm{T},\gamma\gamma}$ and 2\% at
high $p_{\mathrm{T},\gamma\gamma}$.

The distributions in the event shape variables $a_{\mathrm{T},\gamma\gamma}$
(transverse thrust) and $\phi^*_\eta$, shown in Figure~\ref{fig:yy_shapes}, can
also be divided into regions of low and high values of the respective shape
variable, with transitions appearing around $a_{\mathrm{T},\gamma\gamma}\approx
70~\GeV$ and $\phi^*_\eta\approx 5$, respectively. These transitions are again
due to the interplay between the variable definition and the cuts on the
transverse momenta of the individual photons. A reasonable description of the
overall shape of the distributions is obtained with hybrid isolation at NLO. The
fixed-cone NLO predictions are lower by a nearly constant factor for large
values of the shape variables, by about 5\% for $a_{\mathrm{T},\gamma\gamma}$
and 10\% for $\phi^*_\eta$, and predict a different shape at lower values,
thereby providing an improved description of the experimental data at low values
of the shape variables (and at large $\phi^*_\eta$).  For our central
fragmentation-scale choice, the single fragmentation contribution becomes
comparable to, or larger than, the direct contribution in the lowest bins.  This
decomposition is scale- and scheme-dependent and occurs in a region where the
fixed-order expansion is no longer reliable.  At this order the contribution
with two fragmentation functions vanishes for both observables, since it
requires the two photons to be exactly back-to-back in the transverse plane.

The distribution in the acoplanarity angle $\phi_{{\rm
    acop}}=\pi-\Delta\phi_{\gamma\gamma}$, shown in Figure~\ref{fig:yy_piMDphi}, is also
described reasonably well at NLO with hybrid isolation. The kinematical feature
that is observed at large values of this shape variable is due to the angular
separation cut $\Delta R_{\gamma\gamma} > 0.4$. The application of fixed-cone
isolation improves the description of the data at low-to-medium values,
$0.05<\phi_{{\rm acop}}<0.2$, but leads to a deterioration for even lower
values, which correspond to the approach to the exact back-to-back limit. The
single fragmentation contributions remain at the level of a few per cent in the
bulk of the distribution, and increase towards lower values of $\phi_{{\rm
    acop}}$. They become dominant only where the fixed-cone prediction itself becomes
unreliable. Again, there is no contribution from the double fragmentation
process, due to its exact back-to-back kinematics in the transverse plane at
this order.

\section{Conclusions}
\label{sec:conc}

In this paper, we computed the NNLO QCD corrections to di-photon production at
hadron colliders, including the direct photon radiation process and the
production of photons through the fragmentation of partons. Both processes are
closely intertwined at higher orders in perturbation theory through the presence
of collinear parton--photon singularities in the direct processes, which are
compensated in the mass factorisation of the photon fragmentation functions. Our
predictions are implemented in the \nnlojet parton-level event
generator~\cite{NNLOJET:2025rno}, and they allow us, for the first time, to
compute di-photon observables with the same fixed-cone photon isolation
prescription at NNLO as has been used in all experimental measurements so
far. Previous NNLO~\cite{Catani:2011qz,Campbell:2016yrh,Gehrmann:2020oec} and
N3LO~\cite{Czakon:2026zhi} calculations used idealised photon isolation
prescriptions~\cite{Frixione:1998jh,Siegert:2016bre} throughout, which made it
possible to discard all fragmentation processes.

In the genuine di-photon distributions, we observe that the NNLO predictions
with fixed-cone isolation are typically smaller by a few per cent (depending on
the observable and on the parametrisation of the parton-to-photon fragmentation
functions) than the predictions obtained at this order with the idealised hybrid
isolation prescription. These differences become larger in extreme kinematical
regions, where the Born-level process is kinematically suppressed, or for
distributions that correspond to di-photon-plus-parton final states at Born
level (which we compute to NLO only). In these cases, the fixed-cone predictions
are considerably lower (by up to 30\% or more in the most extreme cases) than
the hybrid-isolation predictions, yielding a different shape and often an
improved description of the experimental data.

The photon fragmentation functions obey inhomogeneous evolution equations with
poorly constrained boundary conditions.  The difference between fixed-cone
predictions obtained with different parametrisations (BFG2~\cite{Bourhis:1997yu}
and GRV~\cite{Gluck:1992zx}) is typically about 2\%, although the fragmentation
functions differ by a much larger amount in the parameter regions that are of
relevance to the observables presented here.  This feature can be understood
from the dominance of the direct photon processes in most observables, which
leaves only relatively small contributions from single fragmentation and
double fragmentation processes, at the level of a few per cent
and below 0.1\%, respectively.

Higher-order calculations for photonic final states are considerably simpler for
hybrid than for fixed-cone isolation prescriptions. Our results demonstrate that
the difference between the isolation prescriptions amounts to a small constant
offset between the predictions in the bulk of the distributions, and has
non-trivial features only in more extreme kinematical situations. This small
offset in the bulk could potentially even be accounted for by an adjustment of
the hybrid isolation parameters, thereby giving further support to the
application of idealised photon isolation procedures. On the other hand, we
observed that, in those kinematical regions where differences between idealised
and realistic photon isolation become more pronounced, the realistic fixed-cone
isolation often provides an improved description of the experimental data. This
often occurs in the same regions that are potentially sensitive to resummation
effects (e.g.\ for low values of event shape variables), thereby motivating
further investigation into the interplay of photon isolation and resummation.

Our results also establish the magnitude of the numerical spread among
predictions that are obtained with different parametrisations of the photon
fragmentation functions.  For most of the kinematic range considered here, the
differences between the two parametrisations are smaller than the corresponding
fixed-order scale uncertainties.  With N3LO
calculations now becoming available~\cite{Czakon:2026zhi} at per-cent-level precision, the uncertainty
on the photon fragmentation functions could become a limiting factor in the
theory predictions. Dedicated experimental studies to better constrain the
photon fragmentation functions will then be needed to overcome these
limitations.

\section*{Acknowledgements}
The authors thank Gabriele Fiore, Aude Gehrmann--De Ridder, Matteo Marcoli,
Francesco Merlotti and Robin Sch\"urmann for useful discussions. This work has
received funding from the Swiss National Science Foundation (SNF) under contract
240015, from the European Union's Horizon 2020 research and innovation programme
under grant agreement 101019620 (European Research Council Advanced Grant TOPUP) and
grant agreement 101149076 (Marie Sk\l{}odowska-Curie Action HIPFLAPP) and from
the Deutsche Forschungsgemeinschaft (DFG, German Research Foundation) under
grant 396021762-TRR 257.

\bibliographystyle{JHEP}
\bibliography{bib_GG_fix}

\end{document}